\pdfoutput=1
\documentclass[sigplan,10pt,screen]{acmart}
\renewcommand\footnotetextcopyrightpermission[1]{}

\usepackage{epsfig,endnotes}
\usepackage[T1]{fontenc}
\usepackage{amsmath,amsthm}
\usepackage{newtxtext}
\usepackage{newtxmath}
\usepackage[ruled, noend, vlined]{algorithm2e}
\usepackage{listings}
\usepackage{xcolor}
\usepackage{colortbl}
\usepackage{balance}
\usepackage{graphicx}
\usepackage[font={small}]{subcaption}
\usepackage{wrapfig}
\usepackage[font={small}]{caption}
\usepackage{booktabs}
\usepackage[export]{adjustbox}
\usepackage{datetime}
\usepackage{enumitem}
\usepackage{multirow}
\usepackage{siunitx}
\usepackage{pifont}
\usepackage{tikz}
\usetikzlibrary{tikzmark,calc}
\usepackage{stackengine}
\usepackage[nameinlink]{cleveref}
\usepackage[title]{appendix}
\usepackage[english]{babel}

\usepackage{threeparttable}
\usepackage{tabularx}
\usepackage{array}

\graphicspath{{./}{figure/}}

\definecolor{codegreen}{rgb}{0,0.6,0}
\definecolor{codegray}{rgb}{0.5,0.5,0.5}
\definecolor{codepurple}{rgb}{0.58,0,0.82}
\definecolor{backcolour}{rgb}{0.95,0.95,0.92}

\lstdefinestyle{mystyle}{
    backgroundcolor=\color{backcolour},
    commentstyle=\color{codegreen},
    keywordstyle=\color{magenta},
    numberstyle=\tiny\color{codegray},
    stringstyle=\color{codepurple},
    basicstyle=\ttfamily\footnotesize,
    breakatwhitespace=false,
    breaklines=true,
    captionpos=b,
    keepspaces=true,
    numbers=left,
    numbersep=5pt,
    showspaces=false,
    showstringspaces=false,
    showtabs=false,
    tabsize=2
}

\definecolor{mygreen}{rgb}{0,0.6,0}
\definecolor{mygray}{rgb}{0.5,0.5,0.5}
\definecolor{mymauve}{rgb}{0.58,0,0.82}
\DeclareMathAlphabet{\mathcal}{OMS}{cmsy}{m}{n}

\newcommand{\boldhdr}[1]{\vspace{0.05in}\noindent{\textbf{#1.}}}

\newcommand{\sys}{\textsc{Timetable}\xspace}
\newcommand{\ectx}{eCtx\xspace}

\DeclareSIUnit{\operation}{op}
\definecolor{ngray}{RGB}{102,102,102}

\newcolumntype{R}[2]{%
  >{\adjustbox{angle=#1,lap=\width-(#2)}\bgroup}%
  l%
  <{\egroup}%
}

\definecolor{bg}{rgb}{0.95,0.95,0.95}
\newcommand{\tblrowrule}{\specialrule{0.25pt}{0.6pt}{0.6pt}}
\newcommand{\tbltight}{\setlength{\aboverulesep}{0.8pt}\setlength{\belowrulesep}{0.8pt}\renewcommand{\arraystretch}{1.02}}

\addto\extrasenglish{%
}

\crefformat{section}{#2\S#1#3}
\crefrangeformat{section}{#3\S#1#4--#5\S#2#6}
\crefmultiformat{section}{#2\S#1#3}{, #2\S#1#3}{, #2\S#1#3}{, #2\S#1#3}
\Crefformat{section}{#2\S#1#3}

\newcounter{magicrownumbers}

\newcommand{\fullfigref}[2]{\hyperref[#1]{Figure~\ref*{#1}(#2)}}

\begin{document}
\hypersetup{
  colorlinks=true,
  linkcolor=purple,
  citecolor=blue,
  urlcolor=magenta,
}

\date{}

\title{\sys: Serving LLM Agents with Efficiency Contexts}

\author{Yi Chen}
\affiliation{\institution{University of Michigan}\country{}}
\author{Kaiming Wang}
\affiliation{\institution{Tsinghua University}\country{}}
\author{Mengze Tang}
\affiliation{\institution{University of Wisconsin--Madison}\country{}}
\author{Youshan Miao}
\affiliation{\institution{Microsoft Research}\country{}}
\author{Fan Yang}
\affiliation{\institution{Microsoft Research}\country{}}
\author{Jing Liu}
\affiliation{\institution{Microsoft Research}\country{}}
\author{Peng Huang}
\affiliation{\institution{University of Michigan}\country{}}

\begin{abstract}
LLM agents have shifted from short, fixed-tool workflows to long-horizon
sessions that synthesize arbitrary actions over large contexts. Between turns,
actions leave idle KV caches in GPU memory while other sessions wait. This
forces a hard trade-off between prefix hit rate and concurrency that depends on
pause duration. Popular serving systems lack pause visibility and prioritize admitting waiting
requests by evicting caches by recency, achieving high concurrency
but sacrificing hit rate and latency. Action-aware systems estimate pauses by action type and pin
or discard whole sessions at pause time, failing on newly composed commands and
state-dependent reruns while still stalling arrivals or losing prefixes.

We propose \sys{}, a serving system for LLM agents built around an abstraction,
\emph{efficiency context} (\ectx). Our key insight is that the serving engine
runs the model that wrote each action, providing foresight into action duration,
though this knowledge is implicit and scattered. The \ectx is a shadow context
invisible to unmodified agents: it reuses the session context in place, appends
earlier observed durations as environment feedback, and uses the model to derive
estimates directly. \sys{} combines \ectx with continuous, block-granular
defer-or-evict decisions and cache-aware scheduling. Across local and frontier
models, the \ectx cuts duration-weighted ordering inversions by 1.9$\times$ to
4.3$\times$. Evaluated on vLLM across three agents and two benchmark suites,
\sys{} achieves up to 2.1$\times$ the throughput of the best baseline (up to
1.8$\times$ with KV offloading) and 2$\times$ to over 10$\times$ lower
90th-percentile time to first response under contention while preserving agent
behavior.
\end{abstract}

\maketitle
\pagestyle{plain}

\section{Introduction}
\label{sec:intro}

Agentic LLM workloads have shifted from short, fixed-tool
workflows~\cite{ReAct2023ICLR,InferCept2024ICML} to long-horizon
agents~\cite{ClaudeCode2025,codex2025,cursor2024,copilot2024,OpenHands2025ICLR,opencode}
that solve open-ended tasks over \emph{tens to hundreds of turns}. Rather than
issuing a few fixed API calls over modest contexts, modern agents synthesize
arbitrary computations \emph{on the fly} while accumulating observations into
large contexts. In a recent production trace~\cite{FreeInferenceTrace2026}, 77\%
of shell commands chain multiple programs and 66\% of Python invocations run
code written at runtime (\cref{subsec:actions}). Meanwhile, a session's KV cache
can exceed the memory of an H100~\cite{KVResidency2026arXiv}.

\begin{figure}[t]
  \centering
  \includegraphics[width=0.92\linewidth]{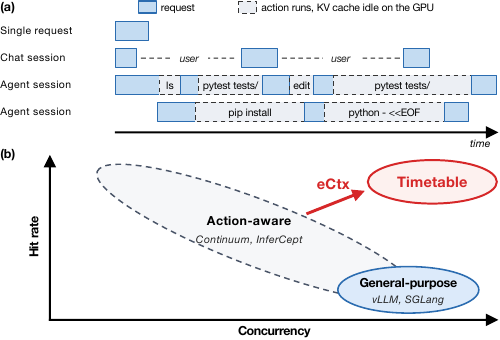}
  \caption{\textbf{Agentic pauses and the hit-rate--concurrency trade-off.} (a)
  Between two requests of an agent session, an action runs and the session's KV
  cache remains idle. (b) Trade-off between prefix
  cache hit rate and session concurrency for serving systems.
  }
  \label{fig:paradigm}
\end{figure}

Despite extensive optimization in LLM serving, supporting these new workloads
efficiently remains challenging. While each action runs outside the model, the
session pauses and leaves its large KV cache idle in GPU memory as requests
from other sessions wait (\fullfigref{fig:paradigm}{a}). Because returning requests
reuse almost their entire cached prefix~\cite{FreeInferenceTrace2026}, the
serving system faces a hard trade-off: defer waiting requests to keep an idle
cache, or evict it and pay recomputation or swap-in latency when the session
returns. This choice trades the paused session's cache hit rate and latency
against system concurrency (\fullfigref{fig:paradigm}{b}). Both eviction and
scheduling therefore depend directly on how long each pause will last.

Popular serving systems today handle single requests, chat, and agent
turns~\cite{KVCacheWild2025ATC,ServeGen2026NSDI} uniformly, without this pause
information. Engines such as vLLM~\cite{vllm2023SOSP} and
SGLang~\cite{SGLang2024NIPS} use \emph{recency} to evict idle KV cache under
memory pressure to admit waiting requests.  This favors concurrency but leaves
returning requests with little cached context (\fullfigref{fig:paradigm}{b}).
Because recency considers elapsed rather than remaining idle time, it can keep a
session that just started a long action while evicting an earlier one about to
return. Other work reduces miss frequency or cost via paged allocation and
prefix sharing~\cite{vllm2023SOSP,SGLang2024NIPS}, compression and
quantization~\cite{H2O2023NeurIPS,SnapKV2024NeurIPS,DeepSeekV41Flash2026}, or
offloading~\cite{CacheGen2024SIGCOMM,Mooncake2025FAST,LMCache2025arXiv,CachedAttention2024ATC},
while schedulers optimize request placement and
ordering~\cite{Orca2022OSDI,BROS2026INFOCOM,DistServe2024OSDI,Splitwise2024ISCA,VirtualTokenCounter2024OSDI,TIEScheduler2026ICML,Parrot2024OSDI,Pie2025SOSP,AutellixAgentix2026NSDI}.
Once GPU memory or host resources saturate under contention, however, they still
face the same trade-off. Without visibility into pause duration, none of them
can make informed eviction or scheduling decisions.

Recent serving systems have begun to recognize agent actions and estimate pause
durations to guide these decisions. InferCept~\cite{InferCept2024ICML} and
Continuum~\cite{Continuum2026arXiv} do so by action type, relying on offline
profiles or earlier calls of the same action, and then preserve, discard, or
swap the session's entire cache to trade concurrency for higher hit rates
(\fullfigref{fig:paradigm}{b}). On modern agents, however, actions span several
orders of magnitude in duration across over a thousand distinct executables,
making offline profiling impractical. Moreover, action type is a poor
predictor, even with online lookup: chained commands rarely map to a single
action type, newly composed programs leave nearly half of actions with no prior
match in the session, and changes in environment state (such as rerunning
\texttt{pytest} after an \texttt{edit}) cause identical commands to vary widely
in duration (\cref{subsec:actions}). Inaccurate estimates and session-level
decisions thus leave these action-aware systems stuck along the trade-off:
either stalling arrivals or losing prefixes.

Our core insight is that agentic LLM serving breaks a long-standing assumption
in conventional caching. In OS page caches, storage systems, and human-paced chats,
future reuse times cannot be observed in advance. This makes Belady's
replacement policy~\cite{Belady1966} optimal but impractical. In an LLM agent, by
contrast, \emph{the serving engine runs the model that just read the session
context and wrote the upcoming action}. That context records both the intent
behind the action and the state it will run against, so the model already knows
what the action will do before it executes. Together with the execution
environment, these determine how long the action will run. Yet today's serving
stack ignores this foresight and tries to guess pause durations from opaque
tool names. The potential gain of leveraging this knowledge is large.  Because
action durations are heavily skewed, identifying long pauses upfront can free
most idle GPU memory with little prefix loss.

Turning this knowledge into a concrete estimate for the serving system,
however, is challenging because it is both \emph{implicit} and
\emph{scattered}. What an action will do exists only as unstructured program
text embedded in a long conversation history. The serving engine cannot read a
duration from raw tokens. Moreover, only the external execution environment
knows its hardware, software, and current load, while the serving system holds
the session context and generated action. Since a serving system can neither
modify users' agents nor probe their execution environments, it cannot obtain a
duration on its own. Adding a heuristic or predictor over command text inside
the serving engine misses both the intent and repository state in the session
context as well as the external environment.

This paper proposes an abstraction, \emph{efficiency context} (\ectx),
that translates such knowledge into concrete duration
estimates. The \ectx is a \emph{shadow context} maintained transparently
around the agent's context: the serving system injects it before inference and
strips its additions before returning each response, so unmodified agents never
see it. While the
agent's context guides how the agent solves the task, the \ectx gathers the
knowledge needed to estimate action duration and affects only serving
performance. To assemble the scattered knowledge without probing user machines,
the \ectx reuses the agent's context and action text in place (preserving
prefix caching), and appends earlier turns' observed durations from
inter-request gaps as feedback reflecting the environment's speed and load. To
translate this implicit knowledge into a concrete number, it asks the model
itself to derive the estimate using its pretrained understanding of software
behavior, thus requiring no retraining, architectural changes, or separate
predictor.

Accurate duration estimates from the \ectx alone, however, are not enough. With
the estimate, Belady's policy can decide what to evict, but it does not decide
whether to evict at all: unlike traditional caches, a serving system can also
\emph{defer} waiting requests to keep an idle cache. Existing action-aware
systems make this defer-or-evict decision at pause time and session granularity,
which falls short for three reasons. First, memory demand is unknown when a
session pauses, as requests of diverse lengths often arrive mid-pause, leaving
pause-time decisions stale when memory shortage arises. Second, this demand
rarely matches a whole session's cache. An arriving request often needs only a
small fraction of the victim context (\cref{subsec:beyond-action}), yet deciding
per cache block requires re-ranking thousands of blocks each step. Third, cache
management and scheduling are coupled: a block idles across both the action and
post-return queue wait, and keeping it pays off only if its owner is admitted
before later arrivals evict it.

We design \sys{}, a serving system for LLM agents that realizes the \ectx and
balances prefix hit rate against system concurrency through continuous,
block-granular KV cache management coupled with request scheduling.  Whenever
an arriving request is short of memory, \sys{} evaluates the cost of evicting
cached blocks of other sessions and the cost of deferring the request based on
how long each session is expected to idle and how many blocks the request
lacks, and it chooses the cheaper option. The scheduler makes this admission
decision and orders the waiting requests to make use of the cache that was
kept. The KV cache manager decides which blocks to give up, and a two-layer
structure over the cached blocks keeps its decisions cheap.

We implemented \sys{} in vLLM and evaluated it with Claude Code, OpenHands, and
OpenCode on SWE-Bench~\cite{SWEBench2024ICLR}, SWE-Bench-Verified, and
TerminalBench~\cite{TerminalBench2026ICLR} against vLLM, InferCept, Continuum,
and ThunderAgent~\cite{ThunderAgent2026ICML}. Across local and frontier models,
the \ectx cuts duration-weighted ordering inversions by 1.9$\times$ to
4.3$\times$ over type-based lookup. \sys{} achieves up to 2.1$\times$ the
throughput of any baseline and reduces 90th-percentile time to first response
under memory contention by 2$\times$ to over 10$\times$ while preserving agent
behavior. Both model-derived estimation in the \ectx and \sys{}'s coupled
scheduler are essential (\cref{subsec:ablation}): restricting the \ectx to a
type-based history median drops throughput by 21\% and raises mean latency by
32\%, while feeding \ectx estimates to Continuum's scheduler instead drops
throughput by 39\% and raises mean latency to 2.6$\times$. Similar gains appear
across other agents, models, and host-memory KV offloading.

This paper makes the following contributions:
  (1) We characterize modern agentic workloads, showing the challenge
    and opportunity for efficiently serving them;
    (2) We propose the \ectx, a transparent shadow-context abstraction
    combining session context, actions, and duration feedback for model-derived
    estimation;
    (3) We design \sys{}, realizing the \ectx with continuous, block-granular
    eviction decisions coupled with request scheduling;
    (4) We implement \sys{} in vLLM and evaluate it across multiple agents,
    models, and benchmarks.

\section{Motivation}
\label{sec:motivation}

We study two sets of traces to characterize modern agentic workloads. The first is
the 16-week FreeInference production trace~\cite{FreeInferenceTrace2026}.
Because it redacts argument values into typed placeholders (command skeletons),
we also collected full-text traces from four coding
agents~\cite{ClaudeCode2025,codex2025,OpenHands2025ICLR,opencode} across three
models~\cite{opus,gpt52026arXiv,GLM2025arXiv} and three
benchmarks~\cite{TerminalBench2026ICLR,swebenchpro2026ICML,frontierswe}. Unless
noted otherwise, statistics below come from FreeInference.

\subsection{Characteristics of Modern Agentic Workloads}
\label{subsec:actions}

\begin{figure}[t!]
  \centering
  \includegraphics[width=\linewidth]{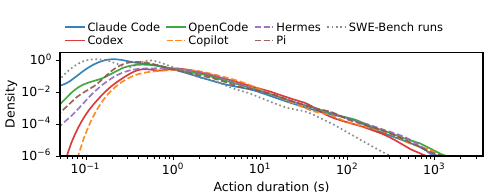}
  \caption{\textbf{Action duration distributions across agents in the
  FreeInference trace and our SWE-Bench runs (log--log scale).}}
  \label{fig:action-duration-by-agent}
\end{figure}

\boldhdr{Action pauses dominate sessions and are heavily skewed}
Between consecutive requests, 94\% of pauses are external tool calls rather
than user think time. Sessions issue a median of 40 actions (199 at the 90th
percentile) and spend 2.4$\times$ as long waiting for actions as running model
inference. Action durations span four orders of magnitude for every agent, from
0.1\,s to beyond 1,000\,s (\Cref{fig:action-duration-by-agent}), and are
heavily skewed: the 15\% of actions lasting 10\,s or longer account for 92\% of
total action wait time. Within a single session, 57\% of sessions with at least
10 turns contain both short (under 2\,s) and long (30\,s or more) pauses,
defeating static per-session policies.

\boldhdr{Diverse executables and command chaining}
The trace spans 1,379 distinct executables. 54\% of actions run through a
generic shell tool, and 77\% of shell commands chain multiple programs via
operators or pipes. A shell command invokes 3 executables at the median and 8
at the 90th percentile, and it is unclear which one is the bottleneck of the
action. Both executable diversity and chaining grew over the 16-week
trace.

\boldhdr{Agents write new programs at runtime}
The FreeInference trace records each action's tool name, first executable, and
argument count. Even under this coarse novelty check, 43\% of tool calls have
no earlier match in their session. The traces reveal why: agents
compose new code on the fly instead of calling fixed commands. Among Python
calls, 66\% run an inline program via \texttt{python -c} or heredocs. In the
full-text traces, 99.6\% of inline heredocs never recur in their session.

\boldhdr{A repeated command is not repeated work}
Even when an agent runs the exact same command again, the environment state has
usually changed: the agent has edited source files, installed a dependency, or
modified the command's input. In our full-text traces, 75\% of repeated actions
have another action intervening between the two runs, rising to 89\% when the
first run failed. As a result, the duration ratio between repeated runs reaches
72$\times$ at the 90th percentile (and 160$\times$ when a failed test later
passes).

\boldhdr{Challenges for serving systems}
Most general-purpose serving systems evict KV cache by recency (LRU). Recency
works well in traditional caches that hold thousands of items with temporal
locality, where cold entries stay cold and have room to drift to the LRU tail.
Agentic LLM serving breaks both assumptions. First, an action pause is bounded
and guarantees a return once the action finishes, so \emph{elapsed} idle time
is a poor proxy for \emph{remaining} idle time. Ordering by pause start rather
than expected pause end protects a newly started long action while evicting a
soon-to-return session.
On replayed FreeInference traces, LRU reaches only a
0.517 hit rate versus 0.713 for Belady~\cite{FancyEviction2026arXiv}. Second,
large contexts shrink effective cache capacity to tens of sessions or fewer,
which turn such mistakes into thrashing as LRU evicts returning contexts before
newly started long actions stay idle long enough to age out.

Action-aware serving systems instead try to estimate the durations. However,
these dynamic characteristics leave estimators that look up earlier durations by
action type or command skeleton with a hard accuracy--coverage trade-off (as in
InferCept~\cite{InferCept2024ICML} and Continuum~\cite{Continuum2026arXiv}). In
an online simulation predicting each shell call from its group's prior
within-session mean, grouping by tool name covers 98\% of calls but suffers a
3.05$\times$ median error, whereas matching the full command skeleton reduces
median error to 1.31$\times$ but leaves 63\% of calls unmatched. This estimation
gap directly hurts end-to-end serving performance.  With the serving system
unchanged, a type-based history mean yields 21\% lower throughput and 36\%
higher mean latency than the \ectx (\cref{subsec:ablation}).

\subsection{Scattered and Implicit Duration Knowledge}
\label{subsec:knowledge}

Although an action's duration cannot be looked up by its type or skeleton, our
insight is that the knowledge about the action is available beforehand across
the agent harness, the model, the execution environment, and the serving
system.

\boldhdr{Model}
Each action is a specific program that the model writes to solve a specific
problem. The agent harness keeps the session context, which records the
intention behind the action and the state that the action will run against, so
the model understands what work the action will perform before it runs. When an
agent reruns a command, the context distinguishes the two runs, because it
records the edits or newly installed dependencies in between. For instance, 18\%
of actions lasting 60\,s or more begin with an explicit \texttt{sleep} command
to wait for a background job, where the intended wait is written directly into
the action text but invisible to a tool-name lookup.

\boldhdr{Execution environment}
Action runtime also depends on the hardware and software executing it.  For the
same TerminalBench actions, a 2.8\,GHz and a 3.5\,GHz core differ by
1.69$\times$. The same test suite also takes varying time under different load
or dependency versions. Only the execution environment knows the specifications
and runtime conditions.
Although both are available before the action runs, neither the context of the
session nor the request describes them.

\boldhdr{Serving system}
The serving system needs a duration estimate to improve its efficiency, but it
cannot obtain one from either source directly. While it runs the model and
holds the context, the model's understanding of the action remains implicit
across raw tokens and conversation history. Meanwhile, its only window into the
external environment is the time gap between a response and the next request.
No existing mechanism brings both parts together, and the serving system can
neither modify users' agents nor access their environments.

\subsection{Policy Challenges Beyond Estimates}
\label{subsec:beyond-action}

\begin{table}[t]
\centering\scriptsize
\setlength{\tabcolsep}{2.5pt}
\tbltight
\begin{tabular}{@{}l>{\centering\arraybackslash}m{0.18\columnwidth}c>{\centering\arraybackslash}m{0.18\columnwidth}>{\centering\arraybackslash}m{0.18\columnwidth}@{}}
\toprule
\textbf{System} & \textbf{Duration estimate} & \textbf{Granularity} & \textbf{Decision timing} & \textbf{Scheduler coupling} \\
\midrule
vLLM~\cite{vllm2023SOSP} & None & Block & At eviction (LRU) & None \\
\tblrowrule
InferCept~\cite{InferCept2024ICML} & Action type or wait & Session & At pause, per step & None \\
\tblrowrule
Continuum~\cite{Continuum2026arXiv} & Action type & Session & Once at pause & Pinned-first priority \\
\tblrowrule
ThunderAgent~\cite{ThunderAgent2026ICML} & Elapsed wait & Session & Every 5\,s & Concurrency cap \\
\tblrowrule
\sys & Action and env. & Block & At every shortage & Joint with eviction \\
\bottomrule
\end{tabular}
\caption{\textbf{Comparison of agentic serving policies.}}
\label{tab:compare}
\end{table}

Even accurate duration estimates do not suffice without the right serving
policy. \Cref{tab:compare} compares existing policies. We make
three observations that explain why they fall short.

\boldhdr{A memory shortage rarely matches a whole context} Pause-aware systems
decide at session granularity, preserving or discarding an entire context. Yet
a request's memory shortfall (its needed memory minus free blocks) is unrelated
to the size of any cached context. Across admissions requiring eviction
(\cref{sec:evaluation}), arriving requests typically lacked tens to
a few hundred blocks while each cached context held around 2,000 blocks. In
37\% to 70\% of cases, the shortfall was under 10\% of the cheapest cached
context. Session-wide decisions thus cannot evict only the needed blocks at
low recompute cost.

\boldhdr{The shortage is not known when the session pauses}
As agents tackle more complex tasks, their contexts grow both large and uneven.
A session's context grows from a median of 26K tokens at turn 0 to 224K at turn
500. In our evaluation (\cref{sec:evaluation}), a typical session occupies 29\%
to 39\% of the KV cache (up to 73\%), while in Microsoft's production traces a
99th-percentile session can exceed the memory of an
H100~\cite{KVResidency2026arXiv}. Because active sessions are at different
trajectory stages, their context sizes vary widely. The problem arises because
the memory shortage time rarely coincides with session pause time.  Actions
over 5\,s account for 95\% of idle time, and 45\% see another session's request
arrive before the pause ends. Even a pausing session's own next tool output
spans 128 tokens at the median to 8,974 at the 99th percentile and is
uncorrelated with pause duration (Spearman $\rho = 0.02$). Thus, a decision
made at a pause acts on stale state. Even rechecking per step at session
granularity~\cite{InferCept2024ICML} still forces an all-or-nothing choice
rather than matching the actual shortage.

\boldhdr{Cache management and scheduling are coupled}
Most serving systems treat KV cache management and scheduling separately, yet
the two are coupled in both directions. First, cache management needs to know
when a block is next used, which spans both the action duration and post-return
queue wait.
Under load, a returning request's queue waiting time can be comparable to the
action duration itself (\cref{sec:evaluation}). Thus, KV cache management must
account for the scheduler's effect.

In the other direction, the scheduler's admission order also depends on earlier
KV cache management decisions. A preserved KV cache block is useful only if the
scheduler chooses to admit its owner before admitting other sessions that may
evict it. For instance, even Belady's policy~\cite{Belady1966} with the true
durations gains nothing over vLLM when paired with vLLM's FCFS queuing
(\cref{subsec:ablation}).
Existing cache-aware heuristics also fall short. Ordering by cached prefix
length~\cite{SGLang2024NIPS} favors returning sessions whose cache survived but
ranks every new session last however little memory it needs
(\cref{subsec:ablation}). Strictly prioritizing pinned sessions over other
arrivals~\cite{Continuum2026arXiv} stalls new sessions regardless of current
admission cost.

\section{The Efficiency Context}
\label{sec:ectx}

It is hard to estimate the duration of an action when most commands are chained,
newly written, or run in different environments (\cref{subsec:actions}). There
exist several ways to obtain the estimate. One is to ask the agent to directly
report a duration hint, but this means modifying every agent and does not work
for closed-source ones. Another is to look up the historical duration for the
same type of action, which ignores what the action does (\cref{subsec:actions}).
A dedicated predictor over the action text would miss the intent of the action
and the state it runs against, as both are in the session context. A predictor
over model internals needs training for each model and still has no information
about the environment. Since the served model already reads the session context
to generate each action, we instead let the model itself derive the estimate.

\begin{figure}[t]
\begin{lstlisting}[basicstyle=\ttfamily\fontsize{6}{7.4}\selectfont,numbers=none,frame=single,xleftmargin=0pt,columns=fullflexible,keepspaces=true,breaklines=false]
struct eCtx {
  context     : Tokens  // from the agent harness
  action      : Action  // from the model
  instruction : Text    // fixed by the eCtx: how to estimate the duration
  feedback    : List<(
      action    : Action,   // an earlier action, or the model's summary of it
      estimated : Seconds,  // the model's estimate for it
      observed  : Seconds   // from the serving system: how long it took
  )>
}

// derived by the model; read by the serving system
estimate(eCtx) -> Seconds
\end{lstlisting}
  \caption{\textbf{The \ectx representation and contract.}}
  \label{fig:ectx-struct}
\end{figure}

We propose the \emph{efficiency context} (\ectx): a representation of the
scattered and implicit knowledge of what an action will do and where it will
run, and a contract to translate this knowledge into one concrete estimate of
the action's duration (\Cref{fig:ectx-struct}). It brings together the
session context, the action, and execution environment
(\cref{subsec:knowledge}), and specifies how a serving system obtains a duration
estimate that it can use for KV cache management and scheduling
(\cref{sec:design}).

Beyond accuracy, the \ectx has three requirements. (1) \emph{Transparency}. The
agent stays unmodified and never sees the \ectx. (2) \emph{Neutrality}. The
\ectx preserves agent accuracy and behavior. (3) \emph{Low overhead}. Cost must
not outweigh gains.

\subsection{Contents of the \ectx}
\label{subsec:ectx}

\begin{figure}[t]
  \centering
  \includegraphics[width=0.91\linewidth]{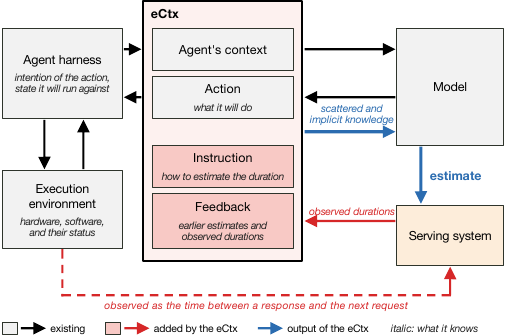}
  \caption{\textbf{The \ectx as a shadow context.}}
  \label{fig:efficiency-context}
\end{figure}

To keep the \ectx lightweight and transparent, we build it as a \emph{shadow
context} around the agent's context. The agent maintains and sends its context
as usual. As \Cref{fig:efficiency-context} shows, while the serving system
reuses that context in place, \ectx injects the lacking knowledge about the
action duration, and strips both the additions and the returned estimate before
replying. Because the agent's context is reused in place, the model never
reprocesses it to produce the estimate.

Passing environment state explicitly via hardware specifications and load
metrics would require privileged probes in every user environment, and it is
hard to know which metrics will govern an action's runtime. Instead, the \ectx
captures the environment through \emph{feedback} from earlier actions in the
same session: each entry records an earlier action (or summary), its estimate,
and its observed duration. This duration already captures the combined effect of
hardware, software, and load without probing the environment. The serving system
obtains it directly from the gap between a response and the next request and
feeds it back so the model can calibrate later estimates.

\begin{figure}[t]
  \centering
  \includegraphics[width=0.90\linewidth]{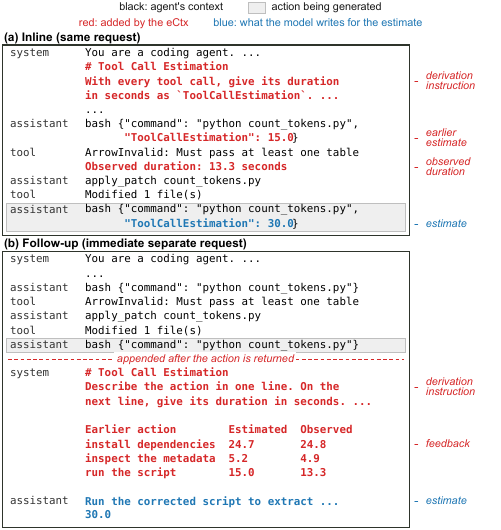}
  \caption{\textbf{An example \ectx in the \emph{inline} and \emph{follow-up}
  implementations.} The agent harness sends only the black text and sees neither
  the red additions nor the blue estimate.}
  \label{fig:ectx-example}
\end{figure}

\subsection{Inline and Follow-Up Implementations}
\label{subsec:ectx-forms}

The \ectx has two modes: \emph{inline} estimates in the same request and
\emph{follow-up} in a separate request. In \emph{inline} mode
(\fullfigref{fig:ectx-example}{a}), the serving system injects the instruction
into the system message and feedback into earlier turns. The model emits the
action and \texttt{ToolCallEstimation} together, and the serving system strips
the estimate before replying. On later turns, it deterministically reinserts
earlier estimates (15.0\,s for the first \texttt{count\_tokens.py} run) and
appends observed durations (13.3\,s) to tool outputs so requests share their
prefix. After the agent fixes the script, this feedback helps the model raise
its rerun estimate to 30.0\,s. As a result, \emph{inline} mode adds modest
prompt overhead, a few output tokens, and no extra request
(\cref{subsec:correctness}).

However, \emph{inline} estimation does not suit two kinds of models. A reasoning
model may spend extra chain-of-thought tokens on the estimate and delay the
action. A prompt-sensitive model may produce a different action when the prompt
changes slightly. For these models, \emph{follow-up} estimation
(\fullfigref{fig:ectx-example}{b}) runs the agent's request unchanged and
returns the action immediately. In parallel, the serving system appends the
derivation instruction and a bounded table of recent actions to the cached
prefix and runs a short prefill and bounded decode that reuses the session's
cached blocks. To avoid queuing delay, the scheduler runs the follow-up as a
continuation of the request while pinning its KV blocks, and cancels it
immediately if the agent returns first. On completion, the model outputs an
estimate and a one-line summary for feedback, and the serving system drops the
appended KV blocks.

\subsection{Hybrid Estimation}
\label{subsec:ectx-hybrid}

To break the accuracy--coverage trade-off (\cref{subsec:actions}), the \ectx
supplements model estimates with history statistics for repetitive, stable
actions (\emph{e.g.}, \verb|ls| or file viewing, \cref{subsec:estimation}). Its
\emph{selector} groups actions by class (\cref{sec:implementation}) and chooses
history over the model only when a class has enough low-variance observations.
Since the model can estimate every action, the classes do not have to be made
coarse to cover more actions. Though a chained command is harder to classify,
the selector falls back to the model's estimate when the durations observed for
its class have high variance. In \emph{follow-up} mode, choosing history skips
the second prefill and decode. On workloads with fixed, low-variance tools,
hybrid estimation reduces naturally to history lookup without changing the
serving system.

\section{\sys}
\label{sec:design}

\begin{figure}[t!]
  \centering
  \includegraphics[width=0.92\linewidth]{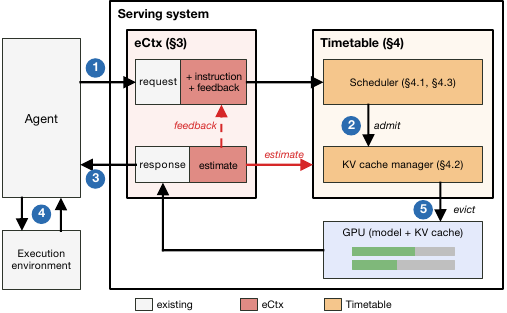}
  \caption{\textbf{Architecture of \sys.}}
  \label{fig:sysarch}
\end{figure}

\sys{} redesigns the serving engine's KV cache manager and scheduler around the
\ectx (\Cref{fig:sysarch}): (1)~When a request arrives, the request hook
attaches the \ectx (\cref{sec:ectx}). (2)~Before each inference step, the
scheduler orders waiting requests (\cref{subsec:scheduling}) and decides on a
memory shortage whether to defer a request or evict idle blocks
(\cref{subsec:price}). (3)~When a response emits an action, the \ectx extracts
the duration estimate for \sys{} and strips it from the response, while \sys{}
moves the session's KV blocks into the idle pool. (4)~The action then runs in
the execution environment. (5)~Whenever a request needs memory, the cache
manager evicts the lowest-ranked blocks from the idle pool
(\cref{subsec:kv-cache-management}).

\subsection{Admission: Defer or Evict}
\label{subsec:price}

Admitting a request whenever enough idle blocks exist is not always best,
because evicting blocks trades their owners' later recomputation or swap-in
latency against system concurrency (\cref{sec:intro}). With the estimates from
the \ectx, \sys{} compares the total latency added by deferring the request with
that added by evicting, and takes the cheaper option. (\Cref{app:notation}
summarizes all symbols.)

\boldhdr{The Costs of Either Side of the Trade-off}
A memory shortage occurs when a request to be admitted $q$ has
$B^{\mathsf{need}}$ uncached blocks to be allocated but only $B^{\mathsf{free}}
< B^{\mathsf{need}}$ free blocks owned by no session are available. Let
$\mathcal{V}$ be the victim set of $B^{\mathsf{need}} - B^{\mathsf{free}}$
lowest-ranked idle blocks (\cref{subsec:kv-cache-management}). Evicting
$\mathcal{V}$ forces their owners to rebuild them later, slowing running
sessions under chunked prefill. Because the future batch size is unknown, \sys{}
estimates the total added latency using the current batch size
$n^{\mathsf{run}}$. With $T^{\mathsf{rebuild}}(b)$ denoting the incremental
rebuild time of block $b$ (\cref{sec:implementation}), the eviction cost is
\begin{equation}
C^{\mathsf{evict}} = n^{\mathsf{run}} \sum_{b \in \mathcal{V}} T^{\mathsf{rebuild}}(b).
\label{eq:cevict}
\end{equation}
When nothing is running ($n^{\mathsf{run}} = 0$), $C^{\mathsf{evict}} = 0$ and
\sys{} admits $q$ immediately rather than leaving the GPU idle.

Deferring $q$ holds $\mathcal{V}$ idle while $q$ waits. \sys{} admits no request
behind $q$ during a deferral (\Cref{alg:kvcache-scheduling}), so all
$n^{\mathsf{wait}}$ requests from $q$ onward in the waiting queue $\mathcal{Q}$
(\cref{subsec:scheduling}) are delayed together. These requests wait until one
of two events changes the candidate set. The first is that a paused session $s
\in \mathcal{S}(\mathcal{V})$ owning blocks in $\mathcal{V}$ returns and is
re-admitted after its remaining idle time $T^{\mathsf{idle}}_s =
|\hat{t}^{\mathsf{ret}}_s - t^{\mathsf{now}}| + T^{\mathsf{wait}}_s$
(\cref{subsec:estimation-error}). Sessions already waiting in $\mathcal{Q}$
behind $q$ are excluded from $\mathcal{S}(\mathcal{V})$ because they wait behind
$q$ under the current queue order. If $\mathcal{S}(\mathcal{V})$ is empty, its
minimum is $\infty$. Here $t^{\mathsf{now}}$ is the current time,
$\hat{t}^{\mathsf{ret}}_s$ is the \ectx return time, and $T^{\mathsf{wait}}_s$
is $s$'s expected queue wait (\cref{subsec:scheduling}). The second is that a
running request $s$ finishes after its remaining runtime $T^{\mathsf{left}}_s$
(\cref{subsec:scheduling}) and moves its blocks into the idle pool as new
eviction candidates. Since both costs measure the total latency added across the
affected requests, the deferral cost is
\begin{equation}
C^{\mathsf{defer}} = n^{\mathsf{wait}} \cdot \min\Bigl(\,\min_{s \in \mathcal{S}(\mathcal{V})} T^{\mathsf{idle}}_s,\;
\min_{s\ \mathrm{running}} T^{\mathsf{left}}_s\Bigr).
\label{eq:cdefer}
\end{equation}

\boldhdr{The Decision}
\sys{} evicts $\mathcal{V}$ and admits $q$ if $C^{\mathsf{evict}} \le
C^{\mathsf{defer}}$. Otherwise $q$ waits until the next inference step.
Deferring is cheaper when victims are costly to rebuild and an owner will return
or a running request will finish soon. Evicting is cheaper when an owner will be
away for minutes so other requests can use the memory. One exception is a
running request needing a decode block: preempting it can discard far more
blocks than the single idle block needed, so \sys{} evicts an idle block
unconditionally.

\subsection{KV Cache Management}
\label{subsec:kv-cache-management}

The idle pool holds all blocks that no running request references. These are the
cached blocks of paused or waiting sessions and the free blocks
$B^{\mathsf{free}}$. Sessions that finish without issuing an action release
their blocks immediately as free memory. In \cref{eq:cevict,eq:cdefer}, eviction
cost grows with $T^{\mathsf{rebuild}}$ and deferral cost grows with
$T^{\mathsf{idle}}$, so the best victims are the blocks that are cheap to
rebuild and will stay idle the longest. Because all KV blocks have a fixed size,
we rank each block $b$ by its \emph{keep priority}, defined as its rebuild time
per idle second (with a small floor $\epsilon$ on $T^{\mathsf{idle}}$ to prevent
division by zero):
\begin{equation}
\mathsf{keep}(b) = \frac{T^{\mathsf{rebuild}}(b)}{\max(T^{\mathsf{idle}}(b),\,\epsilon)}.
\label{eq:u}
\end{equation}
\sys{} evicts the lowest-priority block first. For a block $b$,
$T^{\mathsf{idle}}(b)$ is its owner's $T^{\mathsf{idle}}_s$ (or the shortest
$T^{\mathsf{idle}}_s$ among owners for a shared block, counting its rebuild
once). A block ranks low when its owner returns far in the future or returns
into a long queue, and high when it will be reused soon.

\subsection{Scheduling}
\label{subsec:scheduling}

The admission and eviction decisions require $T^{\mathsf{wait}}$ and
$T^{\mathsf{left}}$, which depend on admission order defined by the scheduler.

\boldhdr{Admission Order}
Because cache management and scheduling are coupled
(\cref{subsec:beyond-action}), admission order determines whether returning
sessions actually reuse preserved blocks. \sys{} orders waiting requests by the
product of the blocks they need and their expected runtime:
\begin{equation}
B^{\mathsf{need}} \cdot T^{\mathsf{req}}.
\label{eq:order}
\end{equation}
Classical shortest-job-first (SJF) orders by $T^{\mathsf{req}}$ alone. We also
take $B^{\mathsf{need}}$ into account because KV memory is the bottleneck
resource, and a request that needs many blocks forces more evictions even if it
runs for a short time (\cref{subsec:ablation}). Using $B^{\mathsf{need}}$
rather than total context size links the admission order to the cache: a
returning long-context session with a preserved cache has a small
$B^{\mathsf{need}}$ and runs before cold requests can evict it, while ranking by
total context size would put long warm sessions behind shorter cold ones and
force recomputation. Warm returning sessions and short new sessions both have
small $B^{\mathsf{need}}$ and $T^{\mathsf{req}}$ and run ahead of cold
long-context ones.

\boldhdr{Request Time and Queue Wait}
$T^{\mathsf{req}}$ is the prefill time of missing blocks plus decode time for
the session's median output length (or the global median if unseen). For a
running request, $T^{\mathsf{left}}$ uses the mean remaining output beyond its
current decode length (or $\infty$ if it outruns all prior outputs, removing it
from $C^{\mathsf{defer}}$). Given the queued requests
$\mathcal{Q}^{\mathsf{ahead}}$ ahead of a session under \cref{eq:order}, its
expected queue wait is
\begin{equation}
T^{\mathsf{wait}} = \frac{1}{n^{\mathsf{run}}}\sum_{q \in \mathcal{Q}^{\mathsf{ahead}}} T^{\mathsf{req}}_q ,
\label{eq:wait}
\end{equation}
using $n^{\mathsf{run}} = 1$ when nothing is running. For a paused session,
\sys{} estimates its hypothetical next $B^{\mathsf{need}}$ and
$T^{\mathsf{req}}$ from its evicted blocks, median action-output length, and
median decode length to find $\mathcal{Q}^{\mathsf{ahead}} \subseteq
\mathcal{Q}$ and apply \cref{eq:wait}. Paused sessions stay outside
$\mathcal{Q}$ and do not add to others' $T^{\mathsf{wait}}$.

\boldhdr{Bounded Wait}
Under certain sustained heavy loads, a large request under \cref{eq:order} may
starve behind continuous smaller arrivals. To prevent this, an operator can set
a wait bound $T^{\mathsf{bound}}$: if one or more requests wait longer than
$T^{\mathsf{bound}}$, the longest-waiting one moves to the head of
$\mathcal{Q}$. \sys{} admits that request by eviction without comparing
$C^{\mathsf{evict}}$ and $C^{\mathsf{defer}}$. If running requests leave too few
blocks to admit it immediately, \sys{} protects its cached blocks from eviction
while it waits.

\boldhdr{Putting It Together}
\Cref{alg:kvcache-scheduling} puts these pieces together in a single pass before
each inference step. $C^{\mathsf{defer}}$ is a single-step lower bound, because
a deferred request may still wait while a returning owner runs. \sys{}'s
continuous decision-making takes advantage of the asymmetry between the two
choices: evicting cannot be undone, while a deferral can be revisited at later
steps as the pool and queue change. If a request is not admitted before an
inference step, \sys{} stops scanning $\mathcal{Q}$ so requests behind it do not
take the free blocks it needs. After admitting a request, \sys{} updates
$B^{\mathsf{free}}$ and the queue state before checking the next one. In
\Cref{alg:kvcache-scheduling}, a block is protected if it belongs to an active
follow-up (\cref{subsec:ectx-forms}), a head request exceeding
$T^{\mathsf{bound}}$, or $q$ itself.

\begin{algorithm}[t]
\small
\DontPrintSemicolon
\SetKwFor{When}{when}{}{}%
\SetKwFor{Before}{before}{}{}%
\KwIn{queue $\mathcal{Q}$, running sessions, paused sessions with $\hat{t}^{\mathsf{ret}}$, free blocks $B^{\mathsf{free}}$}
\When{session $s$ pauses on an action}{
    $\hat{t}^{\mathsf{ret}}_s \leftarrow t^{\mathsf{now}} +$ estimate of the \ectx \tcp*{no decision}
}
\Before{every inference step}{
    estimate $T^{\mathsf{req}}_q$ for $q \in \mathcal{Q}$ and $T^{\mathsf{left}}_s$ for running $s$\;
    order $\mathcal{Q}$: oldest $>T^{\mathsf{bound}}$, then $B^{\mathsf{need}}_q T^{\mathsf{req}}_q$ \tcp*{\cref{eq:order}}
    compute $T^{\mathsf{wait}}_s$ and $T^{\mathsf{idle}}_s$ for non-running $s$ \tcp*{\cref{eq:wait}}
    re-rank the idle pool by keep priority \tcp*{\cref{eq:u}}
    \ForEach{$q \in \mathcal{Q}$ in order}{
        \lIf{$B^{\mathsf{free}} \ge B^{\mathsf{need}}_q$}{admit $q$; \textbf{continue}}
        \tcp*[l]{memory shortage ($B^{\mathsf{free}} < B^{\mathsf{need}}_q$)}
        $\mathcal{V} \leftarrow$ lowest unprotected blocks (up to $B^{\mathsf{need}}_q - B^{\mathsf{free}}$)\;
        \lIf{$B^{\mathsf{free}} + |\mathcal{V}| < B^{\mathsf{need}}_q$}{\textbf{break}}
        \eIf{$q$ is oldest $>T^{\mathsf{bound}}$ \textbf{or} $C^{\mathsf{evict}} \le C^{\mathsf{defer}}$}{
            evict $\mathcal{V}$; admit $q$ \tcp*{\cref{eq:cevict,eq:cdefer}}
        }{
            \textbf{break} \tcp*{$q$ waits}
        }
    }
}
\When{a running request needs a block}{
    \lIf{$B^{\mathsf{free}} = 0$}{evict the lowest-ranked unprotected tail block (if none, preempt a running request)}
}
\caption{\textbf{Event-driven KV cache management and scheduling in \sys.}}
\label{alg:kvcache-scheduling}
\end{algorithm}

\subsection{Handling Estimation Error}
\label{subsec:estimation-error}

\sys{} limits the cost of both overestimation and underestimation. If an
estimate is too long, the session's blocks rank too low and may be evicted,
adding a rebuild. If it is too short, the blocks keep a high rank around
$\hat{t}^{\mathsf{ret}}$, so an action that runs slightly past its estimate is
not evicted right away. After that, $|\hat{t}^{\mathsf{ret}} -
t^{\mathsf{now}}|$ grows while the session stays paused, so \sys{} lowers its
rank and reclaims its cache block by block.

\subsection{Ranking the Pool Efficiently}
\label{subsec:optimization}

Every block's keep priority depends on the current time and queue, but
re-ranking every block before each step would scan thousands of cached blocks on
the host CPU. Fortunately, a session's prefix chain already fixes its eviction
order: evicting an earlier block invalidates all blocks behind it, so only the
\emph{tail} block can be evicted individually without discarding the suffix.
\sys{} thus orders sessions by the priority of their tails. Although per-block
rebuild cost grows toward the tail, greedy tail-first eviction approximates
minimum-cost multi-block eviction while updating only one priority per session.

\begin{figure}[t!]
    \centering
    \includegraphics[width=0.90\linewidth]{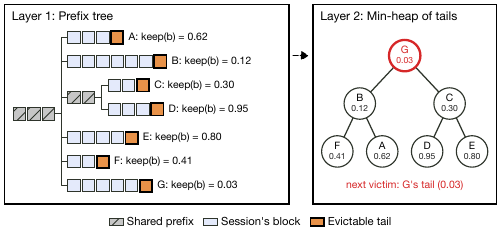}
    \caption{\textbf{Two-layer structure of \sys{}'s idle pool.}}
    \label{fig:pool}
  \end{figure}

\sys{} keeps the pool in two layers (\Cref{fig:pool}). The first is a prefix
tree of cached blocks, and the second is a min-heap over its evictable leaves
(session tails), keyed by keep priority. Each step updates only tail priorities,
and evicting the heap minimum inserts its parent into the heap as a new tail
once all dependent suffixes are evicted.

\section{Implementation}
\label{sec:implementation}

We implement the \ectx and \sys{} in about 8,000 lines of Python on vLLM. The
implementation of the \ectx takes about 2,800 lines and that of \sys{} the rest.
We used AI coding agents to assist with implementation, refactoring, and
experiment scripting for the \ectx and \sys{} prototype. All system design
decisions, code review, and experimental validation were performed by the
authors.

\subsection{Efficiency Context}

\boldhdr{Request and Response Hooks}
The \ectx is implemented as two hooks in the serving API front end, supporting
OpenAI and Anthropic chat and tool-calling APIs. The request hook
deterministically rewrites prompts and tool schemas to inject the instruction
and feedback, reinserting each stripped field verbatim to preserve token-level
prefix matching. It reinserts estimates and observed durations only for turns
still present in the request, so client-side compaction drops older additions
cleanly. The response hook extracts and strips the estimate while preserving the
original format. If no valid duration is extracted, the hook still strips any
estimation field and the \ectx falls back to history statistics without delaying
the response. When a turn issues parallel tool calls, the \ectx uses the longest
estimated duration among them. The two hooks also record response and
next-request timestamps to measure action durations, and track feedback per
concurrent stream (\emph{e.g.}, Claude Code sub-agents).

\boldhdr{Action Classes}
For the selector (\cref{subsec:ectx-hybrid}), an action's class defaults to its
tool name. For shell commands, chained subcommands typically set up the
environment, run the main command, and inspect its output. The \ectx splits the
command on \verb+&&+, \verb+||+, \verb+;+, and \verb+|+ and takes the executable
of the first subcommand that is not a shell built-in (\emph{e.g.}, \verb+cd+,
\verb+export+), or the first one if all are built-ins. For example, \texttt{cd
... \&\& python train.py | grep xxx} maps to \verb+python+. This heuristic is
not exact, because a later command may dominate. However, the selector makes it
fail safe: when a class mixes actions with very different runtimes, high
variance marks it unstable and the selector falls back to the model's estimate.

\boldhdr{Hybrid Estimation}
For each class, the \ectx keeps a sliding window of recent durations per
session. The selector returns the median once enough samples have small median
absolute deviation, and uses the model's estimate otherwise.

\subsection{\sys}

\boldhdr{Rebuild Time Model}
The prefill model behind $T^{\mathsf{rebuild}}$ is profiled offline per model
and GPU, with $T^{\mathsf{rebuild}}(b)$ equal to the prefill time through block
$b$ minus that through the preceding block. With KV cache offloading
(\emph{e.g.}, LMCache~\cite{LMCache2025arXiv}), $T^{\mathsf{rebuild}}(b)$ uses
the profiled transfer time to the GPU, assuming evicted blocks remain in host
memory.

\boldhdr{Block-Pool Accounting}
In vLLM, unhashed free blocks and refcount-zero cached blocks share one free
queue. \sys{} separates them so normal allocation uses only unhashed blocks and
only \sys{} evicts cached blocks. Over cached blocks, \sys{} maintains a prefix
tree and evaluates eviction candidates on a copy-on-write snapshot so deferred
requests do not change the pool. When concurrent prefills create duplicate
physical blocks for the same prefix, \sys{} redirects the duplicate block-table
entry to the existing copy on completion and frees the extra block. For a
multi-stream session (\emph{e.g.}, sub-agents), all streams share one cache: the
session counts as running while any stream runs, and otherwise uses the earliest
$\hat{t}^{\mathsf{ret}}_s$ among its paused streams.

\section{Evaluation}
\label{sec:evaluation}

Our evaluation answers four questions: (1) How accurately does \ectx estimate
(\cref{subsec:estimation}), and does it change the agent's behavior or add
significant overhead (\cref{subsec:correctness})? (2) How does \sys{} perform
end to end (\cref{subsec:performance}) and with KV cache offloading
(\cref{subsec:offload})? (3) How much does each component contribute, and how
sensitive is \sys{} to misestimation (\cref{subsec:ablation},
\Cref{app:misestimation})? (4) How much overhead does the scheduler add
(\cref{subsec:scheduler-overhead})?

\subsection{Experiment Setup}
\label{subsec:setup}

\boldhdr{Workloads and Hardware}
We evaluate across three agents (Claude Code~\cite{ClaudeCode2025},
OpenHands~\cite{OpenHands2025ICLR}, OpenCode~\cite{opencode}) on two benchmark
suites: SWE-Bench~\cite{SWEBench2024ICLR} (including SWE-Bench-Verified) and
TerminalBench~\cite{TerminalBench2026ICLR}. Each task runs in its own Docker
container against one shared serving backend. On an Azure Standard\_\allowbreak
NC24ads\_\allowbreak A100\_v4 node (A100 80GB, 24 vCPUs, 220\,GB), we serve
Devstral-Small-2507~\cite{Devstral2025arXiv} with 10,211 16-token KV blocks
($\approx$163k tokens, at vLLM's default \texttt{gpu-memory-utilization} of 0.9)
using the \emph{inline} \ectx. On an H100 80GB node on SDSC
Expanse~\cite{Expanse2021PEARC} driven by four CloudLab~\cite{cloudlab} c8220 nodes (40 cores,
252\,GB each), we serve the reasoning model GLM-4.7-Flash~\cite{GLM2025arXiv}
using the \emph{follow-up} \ectx (\cref{subsec:ectx-forms}). With the same GPU
memory budget, the H100/GLM configuration can cache about 30\% more tokens than
the A100/Devstral configuration. Compared with the production FreeInference
trace, these coding benchmarks have lighter action-duration tails
(\Cref{fig:action-duration-by-agent}) and shorter contexts
(\cref{subsec:beyond-action}).

\boldhdr{Load and Metrics}
Each job runs one benchmark task as a multi-turn session of sequential requests.
Most runs use open-loop Poisson arrivals. To test the performance of \sys under
different settings, we run the TerminalBench experiment as a fixed batch of
concurrent jobs launched together. All systems share identical task orders and
arrival gaps. Open-loop runs discard an initial warm-up (700\,s in the main
Claude Code setting), then measure a 1200\,s window while keeping load active
until requests arriving in the window finish. We report throughput as requests
completing in the window per minute, per-job time to first response (TTFR), and
latency over requests arriving in the window. The TTFR of a job is the time from
its launch to the first response of its session. Each request has an 1800\,s
timeout, and any failed or aborted request counts as 1800\,s in mean latency and
as unfinished in latency CDFs.

\boldhdr{Baselines}
We compare \sys{} against four baselines on vLLM v0.20.2 (chunked prefill and
prefix caching on), each run from its public code with default settings and
adapted only for tool formats, session id, and session-end signals:
vLLM~\cite{vllm2023SOSP}, InferCept~\cite{InferCept2024ICML},
Continuum~\cite{Continuum2026arXiv}, and
ThunderAgent~\cite{ThunderAgent2026ICML}. All systems share the same GPU-only
(\cref{subsec:performance}) or LMCache host-offloaded (\cref{subsec:offload}) KV
cache configuration, and InferCept estimates action durations with an online
per-tool-type running mean.

\subsection{Accuracy of \ectx}
\label{subsec:estimation}

We evaluate the \ectx on Claude Opus 4.8 and GPT-5.5 across FrontierSWE,
SWE-Bench Pro, and TerminalBench, and on GLM-4.7-Flash and Devstral-Small across
TerminalBench and SWE-Bench Verified. Because unweighted errors are dominated by
noisy short commands, \Cref{tab:estimation-accuracy} also reports
duration-weighted multiplicative error and duration-gap-weighted order
inversions. Tool-name history baselines group by action type (tool name) and
vary across panels because each model produces a different set of actions.

\boldhdr{Overall accuracy}
Across both frontier and local models, hybrid estimation in the \ectx is the
only estimator that both achieves strong unweighted accuracy and low
eviction-order inversions (\Cref{tab:estimation-accuracy}). Tool-name history
mean is skewed by long outliers, while tool-name history median fits short
commands at the cost of ordering and severe duration-weighted error on heavy
tails. Grouping history by action class (\cref{sec:implementation}) still leaves
23\% of actions unseen in our main Claude Code workload and fails to fix
heavy-tail ordering (\cref{subsec:ablation}). Asking the model alone fixes
ordering and contributes to most of the frontier gain, cutting duration-weighted
inversions to 4.7\%. Local models are less accurate than frontier models, but
they still provide better ordering than tool-name history given their ability to
distinguish long actions. For example, on GLM-4.7-Flash, actions lasting at
least 10\,s make up 94\% of total idle time, and the \ectx flags them at 53.5\%
F1 against at most 25.5\% for tool-name history.

Model estimation and history complement each other, and the \ectx leverages both
to improve overall performance. For example, on the frontier traces, the
selector routes variable \verb|python3| calls to the model to reduce median
error from 7.2\,s to 1.6\,s, and it routes stable \verb|cp| calls to history for
45\% within 2$\times$ against 19\% for the model.

\begin{table}[t!]
\small\centering
\setlength{\tabcolsep}{2.1pt}
\tbltight
\renewcommand{\arraystretch}{0.94}
\begin{tabular}{@{}lccccc@{}}
\toprule
& \multicolumn{3}{c}{\textbf{Per-action}} & \multicolumn{2}{c}{\textbf{Duration-weighted}} \\
\cmidrule(lr){2-4} \cmidrule(l){5-6}
& \textbf{MedAE} & \textbf{Mult.} & \textbf{W-2$\times$} & \textbf{Mult.} & \textbf{Inv.} \\
\textbf{Estimator} & (s) & ($\times$) & (\%) & ($\times$) & (\%) \\
\midrule
\multicolumn{6}{@{}l@{}}{\emph{Frontier models (Opus 4.8 and GPT-5.5)}} \\
Tool-name hist.\ mean   & 1.847 & 5.91 & 21.7 & 16.19 & 33.1 \\
Tool-name hist.\ median & 0.065 & 1.81 & 53.1 & 522.15 & 39.8 \\
Model only             & 0.082 & 1.53 & 59.8 & \textbf{2.73} & \textbf{4.7} \\
\ectx (Hybrid)         & \textbf{0.052} & \textbf{1.48} & \textbf{62.4} & 3.78 & 7.7 \\
\tblrowrule
Oracle                 & 0.024 & 1.24 & 77.1 & 2.29 & 2.8 \\
\midrule
\multicolumn{6}{@{}l@{}}{\emph{GLM-4.7-Flash}} \\
Tool-name hist.\ mean   & 10.626 & 16.25 & 7.3 & 9.07 & 40.7 \\
Tool-name hist.\ median & 0.266 & 1.72 & 60.3 & 216.42 & 45.7 \\
Model only             & 0.594 & 4.40 & 23.1 & \textbf{3.22} & \textbf{15.4} \\
\ectx (Hybrid)         & \textbf{0.231} & \textbf{1.55} & \textbf{62.1} & 4.03 & 21.3 \\
\tblrowrule
Oracle                 & 0.175 & 1.40 & 72.8 & 2.42 & 8.3 \\
\midrule
\multicolumn{6}{@{}l@{}}{\emph{Devstral-Small-2507}} \\
Tool-name hist.\ mean   & 0.698 & 2.81 & 36.8 & 2.49 & 52.4 \\
Tool-name hist.\ median & 0.279 & 1.87 & 57.1 & 2.27 & 27.8 \\
Model only              & 0.335 & 1.93 & 50.7 & 3.11 & 17.1 \\
\ectx (Hybrid)          & \textbf{0.136} & \textbf{1.37} & \textbf{71.1} & \textbf{2.07} & \textbf{13.5} \\
\tblrowrule
Oracle                  & 0.073 & 1.19 & 84.3 & 1.63 & 9.8 \\
\bottomrule
\end{tabular}
\caption{\textbf{Estimation accuracy.} For actual $T^{\mathsf{act}}$ and
estimated $\hat{T}^{\mathsf{act}}$ durations, MedAE $=
\mathrm{median}|\hat{T}^{\mathsf{act}}-T^{\mathsf{act}}|$, Mult.\ $=
\exp(\mathrm{median}|\ln(\hat{T}^{\mathsf{act}}/T^{\mathsf{act}})|)$, and
W-2$\times$ is the fraction within 2$\times$. Duration-weighted Mult.\ uses a
$T^{\mathsf{act}}$-weighted median, and Inv.\ weights pairwise inversions
($T^{\mathsf{act}}_j > T^{\mathsf{act}}_i$) by $T^{\mathsf{act}}_j -
T^{\mathsf{act}}_i$ (lower is better except W-2$\times$). Oracle is the
hindsight-optimal selector, and bold marks the best non-oracle value.}
\label{tab:estimation-accuracy}
\end{table}

\begin{figure}[b!]
  \centering
  \includegraphics[width=\linewidth]{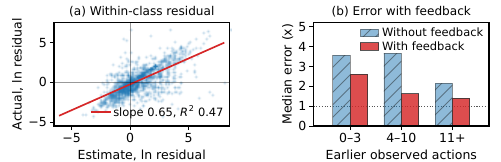}
  \caption{\textbf{Frontier-model estimation.} (a) Within-class residuals. (b)
  Error with and without feedback.}
  \label{fig:llm-estimation}
\end{figure}

\boldhdr{Action content and feedback}
\ectx can both detect action semantics within the same action class and utilize
the feedback. After subtracting each action class's median duration
(\fullfigref{fig:llm-estimation}{a}), estimated and actual residuals still
correlate with Spearman $\rho = 0.71$. For example, two \texttt{python} calls
taking 0.06\,s and 104\,s are estimated at 0.06\,s and 185\,s. In
\fullfigref{fig:llm-estimation}{b}, enabling feedback lowers median error from
3.27$\times$ to 1.87$\times$ and reduces error in every history bin, even in the
11+ bin where longer sessions are easier to estimate.

\subsection{Neutrality and Overhead of \ectx}
\label{subsec:correctness}

\boldhdr{Agent behavior}
\ectx rarely changes the agent's behavior. On 79 SWE-Bench-Verified tasks with
Claude Code and Devstral-Small in \emph{inline} mode, \sys{} and vLLM resolve 29
and 28 tasks (McNemar $p=1.00$) and average 25.9 vs.\ 26.8 turns on completed
runs (Wilcoxon $p=0.66$). On OpenHands with Devstral-Small, they resolve 6 vs.\
7 of 16 mutually graded tasks and average 58.8 vs.\ 58.9 turns. On OpenCode with
GLM-4.7-Flash, \emph{inline} \sys{} matches vLLM's 11.4\% pass rate over 7 runs
of 40 TerminalBench tasks at 21.4 vs.\ 21.2 turns. Across all three agents,
\emph{inline} estimation shows no measurable drift in pass rate or turn count.
\emph{Follow-up} mode leaves the agent's request unmodified and preserves exact
behavior.

\boldhdr{Overhead}
On average, the \emph{inline} \ectx adds 1,123 prompt tokens per request (2.7\%
of prompt length, nearly 90\% in the cached system prompt) and 4.0 output tokens
per action. Each \emph{follow-up} estimation adds 236 prefill tokens and 19
output tokens on average. Those 19 decode steps finish in 1.39\,s at the median.
While a follow-up runs, it pins the session's KV cache. If an action returns
sooner, the scheduler cancels the follow-up, and keeping the cache is usually
the same choice \sys{} would make with the true duration.

\subsection{End-to-End Performance of \sys}
\label{subsec:performance}

\begin{figure}[t!]
  \centering
  \includegraphics[width=\linewidth]{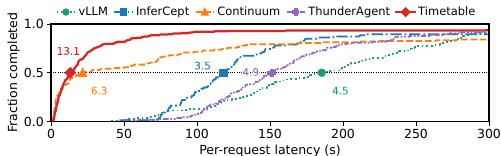}
  \caption{\textbf{Per-request latency CDF at 80\% long-context and 0.6 jobs/min.}
  Labels next to each curve report throughput in req/min.}
  \label{fig:cc-cdf}
\end{figure}

We compare all five systems on Claude Code solving SWE-Bench-Verified on A100
with Devstral-Small. To reflect the growing context lengths in modern agentic
workloads (\cref{subsec:beyond-action}), we split tasks into \emph{long-context}
and \emph{short-context} at the median peak context and run 80\% long-context
tasks at 0.6 jobs/min, while also sweeping this share from 20\% to 80\%
(\Cref{app:context-share}). Unless noted otherwise, the following experiments
use the same workload.

In \Cref{fig:cc-cdf}, \sys{} achieves 2.1$\times$ the throughput of any
baseline. Continuum stays close at the median by admitting fewer sessions, but
its p90 is 18$\times$ ours. The other three baselines have medians above 110\,s
and are slower than \sys{}. This throughput gain does not come at the cost of
tail latency: \sys{}'s p90 latency is 84\,s, 69\% lower than the best baseline
reaching the 90th percentile. For vLLM, InferCept, and ThunderAgent, most of a
session's cache is already evicted when its action returns. The session then
recomputes almost its whole context. Continuum is slow for a different reason.
Since it pins the whole context of almost every admitted session, only a few
sessions fit in GPU memory at a time and the others are blocked, so its TTFR
reaches minutes.

\begin{figure}[t!]
  \centering
  \includegraphics[width=\linewidth]{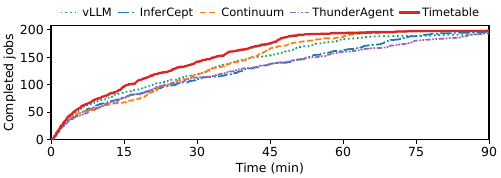}
  \caption{\textbf{Job completion on a 200-job TerminalBench batch.}}
  \label{fig:tb-completion}
\end{figure}

\boldhdr{Job completion time}
\Cref{fig:tb-completion} measures job completion on a 200-job TerminalBench
batch (OpenCode and GLM-4.7-Flash on H100, with a 90\,min job timeout and no
per-request timeout). \sys{} lowers mean job completion time by 17.6\% to 34.4\%
and reaches 90\% completion in 46.2\,min (12.9\% to 38.8\% sooner than the
baselines). It also avoids the severe tail delays of other action-aware systems.
Taking each job's worst request latency, the 90th percentile across the batch is
227\,s under \sys{}, compared with 2,249\,s for Continuum and 1,803\,s for
ThunderAgent. vLLM (135\,s) and InferCept (132\,s) keep shorter tails but finish
the batch much more slowly. Higher prefix-cache hit rates alone do not yield
faster completion: Continuum repeatedly preempts running requests when pinned
caches fill memory, ThunderAgent holds jobs outside the engine to keep 93\% to
95\% hit rates at the cost of multi-minute waits, and InferCept discards cached
KV on most pauses.

\boldhdr{Varying context length}
Across 20\% to 80\% long-context shares at 0.6 jobs/min
(\Cref{app:context-share}, \Cref{fig:cc-ratio}), \sys{} achieves 1.15$\times$ to
2.07$\times$ the throughput of any baseline and 6.7$\times$ to 15.6$\times$
shorter p90 TTFR. At 20\% long-context, Continuum and ThunderAgent achieve lower
mean latency by restricting concurrency, at the cost of lower throughput and far
higher p90 TTFR.

\begin{figure}[t!]
  \centering
  \includegraphics[width=\linewidth]{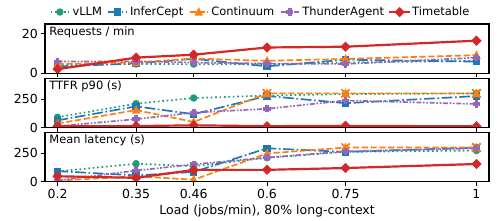}
  \caption{\textbf{Scaling with arrival rate at 80\% long-context.} Crosses mark
  values above the axis.}
  \label{fig:cc-scaling}
\end{figure}

\boldhdr{Varying arrival rate}
\Cref{fig:cc-scaling} varies the job arrival rate. Every baseline saturates by
0.6 jobs/min, while \sys{} achieves 1.8$\times$ to 2.1$\times$ the throughput of
any baseline at 0.6 to 1.0 jobs/min and keeps p90 TTFR below 18\,s at all rates.
vLLM, InferCept, and ThunderAgent saturate because concurrent sessions keep
evicting one another's caches and forcing recomputation. Continuum pins whole
contexts, so only a few sessions fit in GPU memory at a time and new arrivals
stall at higher rates. At 0.6 jobs/min and above, only \sys{} keeps both high
concurrency and a high hit rate (\Cref{app:hit-concurrency}). At lighter loads, \sys{} still has lower TTFR than Continuum, but its mean
latency is higher at 0.2 and 0.46 jobs/min: because \sys{} admits arrivals
rather than leaving the GPU idle, it runs higher concurrency with a lower hit
rate (1.7 vs.\ 1.3 active sessions at 0.35 jobs/min, \Cref{app:hit-concurrency},
\Cref{fig:cc-design}). The resulting partial evictions add recomputation latency
(\cref{sec:discussion}).

\begin{figure}[b!]
  \centering
  \includegraphics[width=\linewidth]{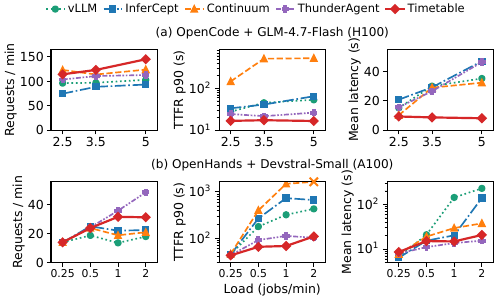}
  \caption{\textbf{Additional agents, models, and hardware.}
  (a)~OpenCode + GLM-4.7-Flash on SWE-Bench-Verified (H100) and
  (b)~OpenHands + Devstral-Small on SWE-Bench (A100). The cross in~(b)
  marks a value above the axis.}
  \label{fig:other-workloads}
\end{figure}

\boldhdr{Other agents, models, and hardware}
Across two additional agent, model, and hardware settings
(\Cref{fig:other-workloads}), \sys{} still outperforms vLLM, InferCept, and
Continuum under load, while its comparison with ThunderAgent depends on action
duration. On OpenCode with GLM-4.7-Flash on H100
(\fullfigref{fig:other-workloads}{a}), \sys{} reaches up to 1.17$\times$ the
throughput of any baseline at high load, keeps p90 TTFR under 18\,s where
Continuum reaches hundreds of seconds, and maintains the lowest mean latency
across all loads, although Continuum has slightly higher throughput at light
load. On OpenHands with Devstral-Small (\fullfigref{fig:other-workloads}{b}),
\sys{} keeps p90 TTFR below any baseline at moderate load, while Continuum
stalls new arrivals at 2 jobs/min. Under high load \sys{} reaches 1.4$\times$
the throughput of the other three baselines, while ThunderAgent achieves higher
throughput and lower mean latency because actions on this workload are mostly
sub-second and program-level admission control suffices.

\subsection{Under KV Cache Offloading}
\label{subsec:offload}

With KV cache offloading, an evicted block is moved to host memory and can later
be reloaded instead of recomputed. We run all systems with
LMCache~\cite{LMCache2025arXiv} 0.4.3 in its default configuration, with host
tiers ranging from 25 to 150\,GiB.

\begin{figure}[t!]
  \centering
  \includegraphics[width=\linewidth]{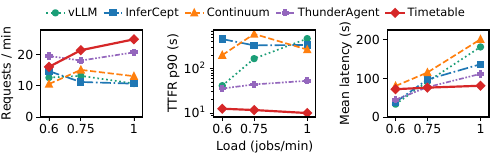}
  \caption{\textbf{Load sweep under a 150\,GiB host tier.}}
  \label{fig:tier-sweep}
\end{figure}

\Cref{fig:tier-sweep} shows the results with a 150\,GiB tier. \sys{} is still
ahead once the baselines saturate. At 1.0 jobs/min, it achieves 1.20$\times$ the
throughput of any baseline, 5.3$\times$ shorter p90 TTFR, and 27.5\% lower mean
latency. The gap is smaller than without offloading, because reloading a
105K-token context takes only 0.67\,s while prefilling it takes seconds. With a
smaller tier, more misses have to be recomputed instead of reloaded, and \sys{}
reaches up to 1.8$\times$ the throughput of any baseline
(\Cref{app:offload-tiers}).

\subsection{Ablation Study}
\label{subsec:ablation}

\begin{figure}[t!]
  \centering
  \includegraphics[width=\linewidth]{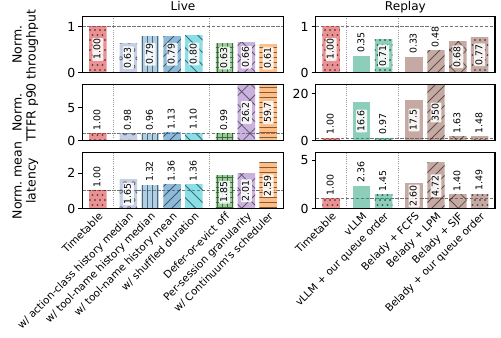}
  \caption{\textbf{Component ablation, normalized to \sys{} on each side.} Left:
  live runs replacing the \ectx (action-class history median, tool-name history
  median or mean, or shuffled durations) or parts of \sys{}. Right: live vLLM
  replay comparing \sys{} (recorded \ectx estimates), vLLM under FCFS and
  \cref{eq:order}, and Belady (without defer-or-evict) under FCFS,
  longest-prefix-match (LPM), SJF ($T^{\mathsf{req}}$), and \cref{eq:order}.
  Bars reaching the top axis are clipped.}
  \label{fig:ablation}
\end{figure}

\sys{}'s gains require both the \ectx's duration estimates and its own
scheduling mechanisms, and the scheduler remains resilient to estimation error
(\Cref{fig:ablation}).

\boldhdr{The \ectx}
Duration estimates from the \ectx are essential (\Cref{fig:ablation}, left).
Replacing the \ectx with any history-only estimator drops throughput by 21\% to
37\% and raises mean latency by 32\% to 65\%, while keeping p90 TTFR close to
\sys{}'s. Splitting shell commands (\emph{w/ action-class history median}) hurts
because 23\% of actions in this workload have no prior class match in a session.
Coarser tool-name history performs no better than shuffled durations because
grouping diverse actions under one tool name hides the gap between short and
long pauses and misorders eviction victims.

\boldhdr{\sys}
Each scheduling mechanism is necessary. Keeping the default \ectx, disabling
defer-or-evict drops throughput by 37\% and raises mean latency to 1.85$\times$
(\Cref{fig:ablation}, left). Session-granularity decisions lose similar
throughput with 26$\times$ higher p90 TTFR, and feeding \ectx estimates to
Continuum's scheduler has a similar effect.

To separate eviction and queue order, we replay recorded turns and pauses
against real vLLM (\Cref{fig:ablation}, right), where Belady evicts by true
remaining action time without $T^{\mathsf{rebuild}}$ or defer-or-evict. Eviction
order alone fails: under FCFS, even Belady matches vLLM because later admissions
evict preserved blocks while returning requests wait, while
LPM~\cite{SGLang2024NIPS} starves new sessions and SJF ignores memory
footprints. Queue order alone also falls short: adding \cref{eq:order} to vLLM
uses no estimates and doubles throughput, and even with Belady it stays well
below \sys{} without defer-or-evict. Defer-or-evict reaches its full gain only
with the \ectx to separate short from long pauses, as shuffled and history
durations show (left). In the replay, full \sys{} adds 40\% throughput and cuts
mean latency by 31\% over vLLM with \cref{eq:order}.

\sys{} also tolerates misestimation (\Cref{app:misestimation}), keeping latency
within 11\% of true durations on OpenHands. Overestimation costs more because
underestimation is recoverable (\cref{subsec:estimation-error}): \sys{} lowers
priority and reclaims blocks as sessions overstay, adding only 3\% to mean
latency when 50\% of evictable actions are underestimated, whereas
overestimating 10\% of kept actions forces recomputation and adds 18\%.

\subsection{Scheduler Overhead}
\label{subsec:scheduler-overhead}

\sys{}'s scheduler adds negligible overhead. With the two-layer pool
(\cref{subsec:optimization}), our Python prototype finishes a scheduling step in
9.7\,ms at the median against an 88\,ms GPU step and runs asynchronously,
leaving the GPU waiting for under 0.1\% of serving time. Because each step
updates only active-session tails and pops only the needed blocks
$|\mathcal{V}|$ from the tail heap instead of scanning all cached blocks,
porting the heap hot path to C++ or Rust would further reduce scheduling
latency.

\section{Discussions}
\label{sec:discussion}

\boldhdr{Untrusted tenants}
In multi-tenant deployments, a tenant may attempt to keep its cache resident by
prompting the model to underestimate its actions. \sys{} lowers the keep
priority of a paused session's blocks the longer its action overstays the
estimate (\cref{subsec:estimation-error}). This limits the gain from each
underestimate but does not prevent short-term gaming. Systematically countering
such manipulation is future work.

\boldhdr{Admission at light load}
At light load, all active sessions are often paused at once
($n^{\mathsf{run}} = 0$). $C^{\mathsf{evict}}$ in \cref{eq:cevict} is then zero,
so \sys{} evicts paused blocks rather than leave the GPU idle. This keeps TTFR
low, but the extra evictions can raise mean latency above baselines that pin
caches and let the GPU sit idle (\cref{subsec:performance}).
\Cref{eq:cevict} underestimates the eviction cost because it uses the current batch
size, whereas evicted owners rebuild later, alongside the newly admitted
sessions. Predicting that batch from remaining session lifetimes and context
growth can let \sys{} keep the GPU idle when eviction costs more.

\boldhdr{Disaggregated serving}
Both the \ectx and \sys{} apply directly to prefill-decode
disaggregation~\cite{DistServe2024OSDI,Mooncake2025FAST,DeepSeekInferenceOverview2025}
(\Cref{app:scale}). The \ectx runs at the API front end, so each emitted
action's estimate reaches \sys{}. \sys{} runs where paused caches reside, on
prefill instances or in a shared KV pool, and prefill instances rebuild evicted
tail blocks incrementally. Its cost model changes only in two inputs:
$T^{\mathsf{rebuild}}(b)$ becomes prefill or reload time, the latter as in our
offloading experiments (\cref{subsec:offload}), and $n^{\mathsf{run}}$ in
\cref{eq:cevict} counts the requests competing for prefill rather than the
decode batch.

\section{Related Work}
\label{sec:related}

\boldhdr{Making the KV Cache Larger and Faster}
Many systems expand KV capacity or cut miss cost via paged allocation and prefix
or chunk
reuse~\cite{vllm2023SOSP,SGLang2024NIPS,Preble2025ICLR,CacheBlend2025EuroSys},
compression and
quantization~\cite{H2O2023NeurIPS,SnapKV2024NeurIPS,cake2025ICLR,PQCache2025SIGMOD,DeepSeekV41Flash2026},
host or storage
offloading~\cite{Mooncake2025FAST,LMCache2025arXiv,IMPRESS2025FAST,OrbitFlow2026VLDB,ContiguousKV2026arXiv},
sparse retrieval and parameter
remapping~\cite{InfiniGen2024OSDI,RetroInfer2026VLDB,Oneiros2025SoCC,SPIN2026arXiv,OasisKV2026arXiv},
or compute-memory and prefill-decode
disaggregation~\cite{DistServe2024OSDI,Splitwise2024ISCA,SYMPHONY2026NSDI}.
These techniques are orthogonal to choosing which idle cache to keep
(\cref{subsec:offload}).

\boldhdr{Serving Multi-Call Programs and Agents}
ALTO~\cite{ALTO2024EuroMLSys}, Parrot~\cite{Parrot2024OSDI}, and
Pie~\cite{Pie2025SOSP} expose program structure. KVCOMM~\cite{KVCOMM2025NeurIPS}
and KVComm~\cite{KVComm2026ICLR} share KV across agents and models,
respectively. Aragog~\cite{Aragog2025arXiv} routes agent steps across models,
and Agentix~\cite{AutellixAgentix2026NSDI} schedules programs without pause
predictions. Closer to \sys{}, InferCept~\cite{InferCept2024ICML} chooses
preserve, discard, or budgeted swap from type profiles or wait time, and
AugServe~\cite{AugServe2026ICML} adds an offline duration predictor.
Continuum~\cite{Continuum2026arXiv} pins sessions by tool-history time-to-live,
ThunderAgent~\cite{ThunderAgent2026ICML} caps concurrency via a decaying token
ledger, and KVFlow~\cite{kvflow2025NeurIPS} orders prefix nodes by steps to next
use in a workflow graph. In contrast, \sys{} uses the served model and feedback
to estimate wall-clock pauses and jointly decide admission deferral and
block-granular eviction (\cref{sec:motivation,sec:evaluation}).
MORI~\cite{MORI2026arXiv} partitions sessions across GPU and host memory by
relative idleness, and TokenCake~\cite{Tokencake2025arXiv} offloads and
prefetches via application hints. Both can incorporate \ectx duration estimates
for offloading and prefetching.

\boldhdr{Cost-Aware Caching and Scheduling}
GreedyDual-Size~\cite{Cao1997USITS} and GDSF~\cite{Cherkasova1998GDSF} evict
objects by miss cost, size, and recency or frequency rather than return time.
IC-Cache~\cite{ICCache2025SOSP} caches prompt-response examples rather than KV
blocks, and Smith's rule~\cite{Smith1956NRLQ} orders jobs by processing time
divided by weight without cache state. \sys{} evicts KV blocks by estimated
pause durations and couples eviction with admission.

\boldhdr{Prediction for LLM Serving}
Prior work predicts output length (including via
self-prompting~\cite{PerceptionOnly2023NeurIPS}) or handles imprecise
estimates~\cite{S32023NeurIPS,Fu2024NeurIPS,TIEScheduler2026ICML,TRAIL2024arXiv,JITServe2026NSDI},
modeling generation rather than external execution. PASTE~\cite{PASTE2026arXiv}
predicts upcoming tool calls to overlap execution with inference, whereas \ectx
estimates pause durations for cache management.

\section{Conclusion}
\label{sec:conclusion}

We propose the efficiency context (\ectx), an abstraction that uses the served
model and observed feedback to estimate agent action durations without modifying
agents. \sys{} combines these estimates with continuous, block-granular
defer-or-evict decisions and cache-aware scheduling. Across three coding agents
and two served models, with and without host-memory offloading, \sys{} achieves
both high concurrency and high prefix reuse. Under memory pressure, it improves
throughput, time to first response, and request latency while preserving agent
behavior.

\section*{Acknowledgements}
We thank CloudLab~\cite{cloudlab} and SDSC Expanse through a NAIRR Pilot grant
for providing machine resources for our experiments. This work was supported in
part by NSF grants CNS-2317751 and CCF-2318937.

{
  \renewcommand{\bibfont}{\normalsize}
  \bibliographystyle{plain}
  \bibliography{bib/reference}
}

\clearpage
\appendix

\section{Notation}
\label{app:notation}

\Cref{tab:notation} summarizes all symbols used in \cref{sec:design}.

\begin{table}[t!]
\centering\small
\tbltight
\begin{tabular}{@{}l@{\quad}p{\dimexpr\columnwidth-2.6cm\relax}@{}}
\toprule
\textbf{Symbol} & \textbf{Meaning} \\
\midrule
\multicolumn{2}{@{}l}{\emph{Instants} $t$} \\
$t^{\mathsf{now}}$ & the current time \\
\tblrowrule
$\hat{t}^{\mathsf{ret}}$ & when a paused session returns from its action, provided by the \ectx; $t^{\mathsf{now}}$ once it waits \\
\midrule
\multicolumn{2}{@{}l}{\emph{Durations} $T$} \\
$T^{\mathsf{wait}}$ & time a session will spend in the queue between returning from its action and being admitted \\
\tblrowrule
$T^{\mathsf{idle}}$ & $|\hat{t}^{\mathsf{ret}} - t^{\mathsf{now}}| + T^{\mathsf{wait}}$, how long a session's cache stays idle from now on \\
\tblrowrule
$T^{\mathsf{req}}$ & time a request runs on the engine, from its admission until its last token \\
\tblrowrule
$T^{\mathsf{left}}$ & time a running request has left until its last token \\
\tblrowrule
$T^{\mathsf{bound}}$ & queue wait after which the longest-waiting request moves to the head and evicts unconditionally \\
\tblrowrule
$T^{\mathsf{rebuild}}(b)^\dagger$ & added time to rebuild $b$ given its cached prefix \\
\tblrowrule
$\epsilon$ & small floor on $T^{\mathsf{idle}}$ in \cref{eq:u} to prevent division by zero \\
\tblrowrule
$C^{\mathsf{evict}}$, $C^{\mathsf{defer}}$ & time cost of admitting a request by eviction; time cost of deferring it \\
\midrule
\multicolumn{2}{@{}l}{\emph{Block counts} $B$} \\
$B^{\mathsf{need}}$ & blocks a request needs beyond its hit blocks, including its expected output \\
\tblrowrule
$B^{\mathsf{free}}$ & blocks owned by no live session \\
\midrule
\multicolumn{2}{@{}l}{\emph{Other}} \\
$n^{\mathsf{run}}$ & number of running sessions (excl. waiting ones) \\
\tblrowrule
$n^{\mathsf{wait}}$ & number of waiting requests in $\mathcal{Q}$ from $q$ onward (excl. paused sessions) \\
\tblrowrule
$\mathcal{Q}$, $\mathcal{Q}^{\mathsf{ahead}}$ & the queue of waiting requests; the requests in the queue ahead of a given request \\
\tblrowrule
$\mathcal{V}$, $\mathcal{S}(\mathcal{V})$ & the victim blocks to evict to admit $q$; the paused sessions owning blocks in $\mathcal{V}$ \\
\tblrowrule
$\mathsf{keep}(b)$ & keep priority of block $b$ (\cref{eq:u}) \\
\bottomrule
\end{tabular}
\caption{\textbf{Notation.} A hat marks an estimate; $b$ is a block. Subscripts $s$, $q$ name a session or request only where two appear. A dagger marks a duration derived from the profiled cost model (\cref{sec:implementation}).}
\label{tab:notation}
\end{table}

\section{Multi-GPU and Disaggregated Serving}
\label{app:scale}

Our prototype is evaluated on a single serving engine, and this appendix
describes how our design applies to larger deployments. The \ectx runs at the
API front end and requires no change under tensor parallelism, pipeline
parallelism, or prefill-decode disaggregation. Across independent replicas,
standard session-affinity routing keeps each session's feedback history on the
same replica.

For \sys{}, tensor and pipeline parallelism shard KV blocks uniformly across
GPUs behind one logical block table and scheduler, so
\cref{eq:cevict,eq:cdefer,eq:u,eq:order,eq:wait} apply unchanged once
$T^{\mathsf{rebuild}}(b)$ is profiled for the multi-GPU setup. Across multiple
independent replicas, session-affinity routing keeps each session's KV cache on
one replica, where \sys{} runs locally without cross-replica coordination.

Under prefill-decode
disaggregation~\cite{DistServe2024OSDI,Mooncake2025FAST,DeepSeekInferenceOverview2025},
each returning request is routed to a prefill instance so long prefills do not
stall ongoing decodes. Paused sessions keep their prefix caches either on
prefill instances or in a shared host-memory or storage KV
pool~\cite{DeepSeekInferenceOverview2025,DeepInferDeploymentQA2026,Mooncake2025FAST}.
On return, the prefill instance recomputes only the missing tail blocks and new
tokens, then sends the KV cache to a decode instance.

In this setting, the \ectx stays at the API front end and sends each emitted
action's estimate to the prefill instance or shared KV pool. Prefill instances
(or the shared KV pool) run \sys{}'s two-layer pool and block-granular eviction
directly because missing tail blocks are rebuilt incrementally on the prefill
side without recomputing the whole prompt. On the prefill side, the eviction
cost adjusts two inputs: $T^{\mathsf{rebuild}}(b)$ captures prefill-side
recomputation (or reload time from the shared pool, as evaluated with a host
tier in \cref{subsec:offload}), and because prefill does not stall running
decode batches, $n^{\mathsf{run}}$ in \cref{eq:cevict} counts the requests
competing on the prefill instance rather than running decode batches. The cost
of deferring (\cref{eq:cdefer}) applies on the prefill queue in the same way. If
a deployment also allows a decode instance to keep a paused session's cache when
its next turn adds only a few new tokens, that decode instance can apply the
same cost comparison to decide between keeping the cache locally, evicting it to
the shared tier, or migrating it to another instance.

\section{Impact of Estimation Accuracy}
\label{app:misestimation}

\begin{figure}[t!]
\centering
\includegraphics[width=\linewidth]{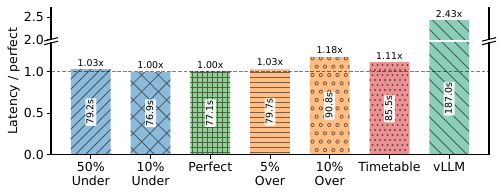}
\caption{\textbf{Effect of misestimation on mean latency.}
\emph{Perfect} uses true durations. \emph{X\% Over} overestimates $X\%$ of
actions whose cache \emph{Perfect} would keep, and \emph{X\% Under}
underestimates $X\%$ of actions whose cache \emph{Perfect} would evict. Labels
inside the bars report mean request latency in seconds.}
\label{fig:misestimation-performance}
\end{figure}

To study how much an estimation error costs, we replay a recorded OpenHands
trace on SWE-Bench with the duration estimate overridden. The trace records each
request, response, and action duration. During replay, an action sleeps for its
recorded duration and the same request is then sent to the same model.
\emph{Perfect} overrides the estimate with the true duration. \emph{Over} and
\emph{Under} test extreme decision flips: \emph{Over} takes the actions whose
cache a perfectly informed \sys{} would keep and overestimates their durations
to infinity, so the cache is evicted instead, while \emph{Under} takes the
actions whose cache it would evict and sets their estimates to zero, initially
keeping the cache until it overstays.

\Cref{fig:misestimation-performance} shows that \sys{}'s tolerance to estimation
error is asymmetric by design rather than insensitivity to estimates.
Underestimating 50\% of actions whose cache should be evicted adds only 3\% to
mean latency, because once an underestimated action passes its estimated return
time, $|\hat{t}^{\mathsf{ret}} - t^{\mathsf{now}}|$ grows and \sys{} lowers the
priority of its cache as it overstays (\cref{subsec:estimation-error}). In
contrast, overestimating just 10\% of actions whose cache should be kept adds
18\% to mean latency, because once an overestimated action's cache is evicted,
it cannot be recovered and must be recomputed on return. Under real \ectx
estimates covering multiplicative over- and underestimates, \sys{} stays within
11\% of the perfect system, while vLLM is 2.43$\times$ slower.

\section{Smaller Host Tiers Under KV Cache Offloading}
\label{app:offload-tiers}

\begin{figure}[t!]
  \centering
  \includegraphics[width=\linewidth]{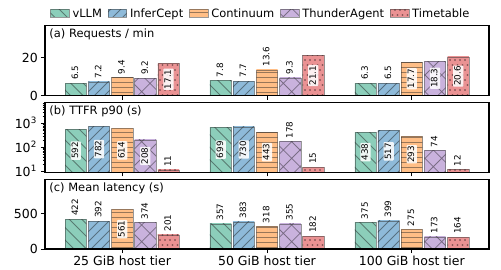}
  \caption{\textbf{25, 50, and 100\,GiB host tiers at 1.5 jobs/min.} Bar labels
  show values.}
  \label{fig:tier-env}
\end{figure}

Shrinking the host tier pushes more evictions into recomputation and increases
\sys{}'s benefit over every baseline (\Cref{fig:tier-env}). At 1.5 jobs/min,
heavier host-tier contention past saturation lowers absolute throughput compared
with 1.0 jobs/min (\Cref{fig:tier-sweep}). A 100\,GiB host tier still absorbs
most spills and keeps the closest baselines near \sys{}, whereas 50\,GiB and
25\,GiB overflow host memory and force recomputation, giving \sys{} 1.8$\times$
throughput, 18.2$\times$ shorter p90 TTFR, and 46\% lower mean latency at
25\,GiB.

\section{Concurrency and Prefix Hit Rate}
\label{app:hit-concurrency}

\begin{figure}[t!]
  \centering
  \includegraphics[width=\linewidth]{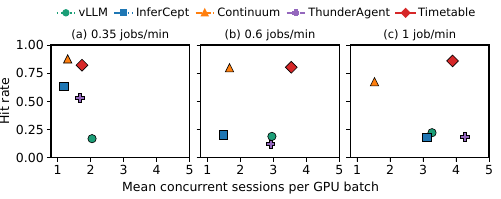}
  \caption{\textbf{Prefix cache hit rate vs.\ mean active concurrency across
  three arrival rates.} Hit rate is the mean per-request prefix-cache hit ratio
  in the main Claude Code setting (\cref{subsec:performance}).}
  \label{fig:cc-design}
\end{figure}

\Cref{fig:cc-design} plots the mean per-request prefix cache hit rate against
mean concurrent sessions per GPU batch across three arrival rates from
\cref{subsec:performance}. Only \sys{} sustains both high concurrency and a high
hit rate as load grows. Continuum keeps a high hit rate at a batch size near 2
by stalling arrivals, while vLLM reaches high concurrency at a low hit rate.
InferCept and ThunderAgent preserve caches at light load (0.35 jobs/min) but
drop to vLLM's hit rate at 0.6 jobs/min and above.

\section{Varying Long-Context Share}
\label{app:context-share}

\begin{figure}[t!]
  \centering
  \includegraphics[width=\linewidth]{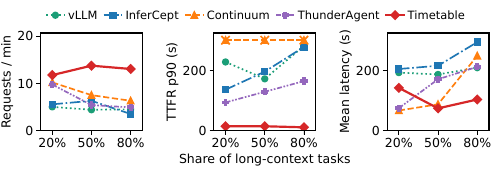}
  \caption{\textbf{Performance across long-context shares at 0.6 jobs/min.}
  Crosses mark values above the axis.}
  \label{fig:cc-ratio}
\end{figure}

\sys{} outperforms every baseline across all long-context shares, and its
benefit becomes larger as contexts grow longer (\Cref{fig:cc-ratio}). Sweeping
the long-context share from 20\% to 80\% at 0.6 jobs/min, \sys{} achieves
1.15$\times$ to 2.07$\times$ the throughput of any baseline and keeps p90 TTFR
6.7$\times$ to 15.6$\times$ shorter. At 20\% long-context, Continuum and
ThunderAgent reach lower mean latency by restricting concurrency at the cost of
lower throughput and far higher TTFR.

\clearpage

\end{document}